\documentclass{article}
\PassOptionsToPackage{numbers,sort&compress}{natbib}

 \usepackage[main, final]{neurips_2026}
 \usepackage{flafter}
 \usepackage{placeins}

\usepackage[utf8]{inputenc} 
\usepackage[T1]{fontenc}    
\usepackage{hyperref}       
\usepackage{url}            
\usepackage{booktabs}       
\usepackage{amsfonts}       
\usepackage{nicefrac}       
\usepackage{microtype}      
\usepackage{xcolor}         
\usepackage{graphicx}
\makeatletter
\define@key{Gin}{embeddedgroup}[]{%
  \@ifundefined{Gread@transgroupfalse}{}{\let\Gread@transgrouptrue\Gread@transgroupfalse}}
\makeatother

\usepackage{amsmath}

\title{Qwen-Audio-3.1-Captioner Technical Report}

\newcommand{\demolink}[3]{%
  \href{#3}{\normalfont\footnotesize
    \makebox[13pt][c]{\raisebox{-.23\height}{\includegraphics[height=11pt]{#1}}}%
    \hspace{3pt}\makebox[54pt][l]{\bfseries #2}%
    \nolinkurl{#3}}}
\author{Qwen-Audio Team, Alibaba Token Foundry, Alibaba Group\\[3pt]
  \demolink{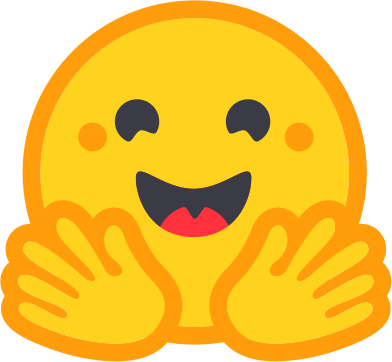}{Hugging Face}{https://huggingface.co/spaces/Jerrister/Qwen-Audio-3.1-Captioner}\\[1pt]
  \demolink{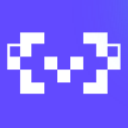}{ModelScope}{https://modelscope.cn/studios/jerr1ster/qwen-audio-3-1-captioner}}
\hypersetup{hidelinks,pdftitle={Qwen-Audio-3.1-Captioner Technical Report}}
\begin{document}
\maketitle
\raggedbottom

\begin{abstract}
We present Qwen-Audio-3.1-Captioner, an audio-language model that
produces dense, structured captions for long-form real-world audio.
Given an input audio, the model generates a single JSON description
organized into five keys: speaker-attributed speech segments with
language, intonation, and other paralinguistic attributes, including
non-verbal vocalizations; sound-event segments with tags and acoustic
descriptions; background segments that track concurrent ambience and
music layers; speaker profiles summarizing voice characteristics; and a
global account of scene and mood. The model interleaves audio windows with
captions that give fine-grained timestamps for overlapping events. A segment
spanning windows appears once with its full interval in the caption for the
window where it ends.
The model is trained through continued pretraining (CPT) and supervised fine-tuning (SFT), followed by GRPO-based reinforcement learning. Its multi-head reward combines rule-based verifiers for transcription accuracy, diarization, and overlap handling with LLM-based judges that assess the semantic quality of sound-event and background descriptions. Evaluations cover speaker-diarized transcription,
sound-event and background description, paralinguistic attributes,
timestamp alignment, and holistic caption quality, demonstrating the
model's ability to convert long, complex audio into faithful structured
descriptions.
\end{abstract}

\begin{figure}[!ht]
\centering
\includegraphics[width=\linewidth,embeddedgroup]{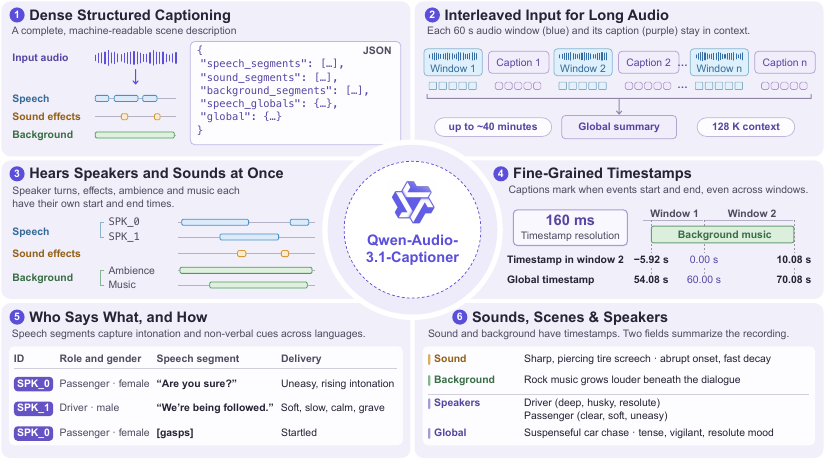}
\caption{\textbf{Overview of Qwen-Audio-3.1-Captioner.} The model timestamps
speech, sound effects and background audio as a recording unfolds, then summarizes
the speakers and the scene.}
\label{fig:teaser}
\end{figure}

\clearpage
\begin{figure}[!ht]
\centering
\makebox[\linewidth][c]{\includegraphics[width=1.00\linewidth]{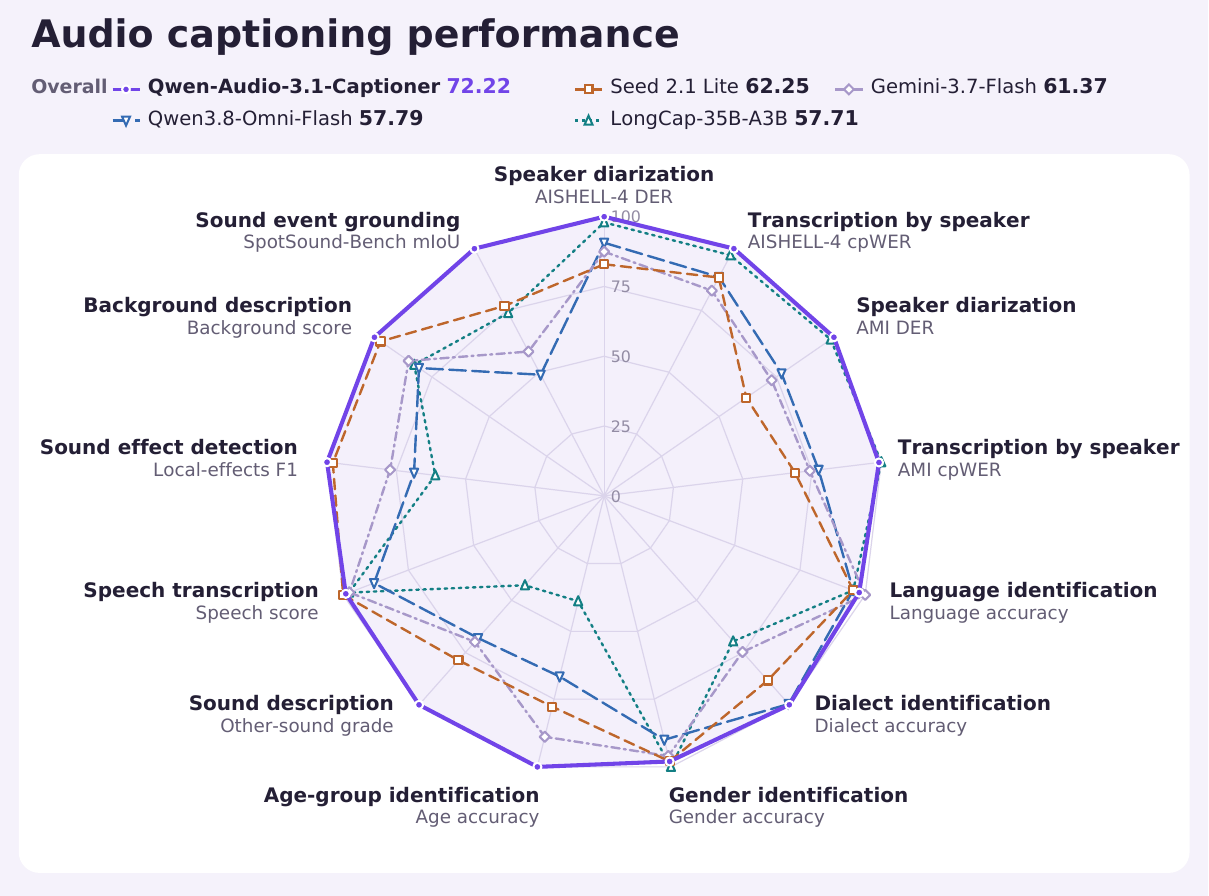}}
\caption{Radar chart comparing five models on speaker diarization and
transcription, speech and speaker attribute identification, and sound
detection, localization and description. Scores on each axis are relative to
the best model on that measure, which scores 100.}
\label{fig:benchmark-radar}
\end{figure}
\FloatBarrier

\section{Introduction}
\label{sec:introduction}

Audio captioning summarizes the content of an audio recording in natural language.
Early studies and benchmarks~\citep{kim2019audiocaps,drossos2020clotho,kim2024enclap,mei2024wavcaps} established the task and have
driven steady progress on describing short clips with a single concise
sentence. As the field matures, real-world audio calls for a richer target:
speakers with identities and manners of speaking, sound events with meaningful
timing, and ambience and music overlapping beneath the foreground. A practical captioning system must therefore
answer several complementary questions at once: who speaks, what they say and
how they say it, what else is audible and when, and what the scene conveys as
a whole. These requirements motivate moving from sentence-level audio
captioning toward dense, structured, and temporally grounded captioning.

Recent work has made substantial progress toward this broader scope, building audio perception on top of capable language models for
recognition, captioning, and audio question answering~\citep{tang2024salmonn, qwenteam2026qwen38omni}.
Captioning itself has been enriched along two axes. Detailed captioners such
as Omni-Captioner~\citep{ma2026omni} lengthen the description, producing
paragraph-level accounts that capture far more than a single sentence, though
still as free-form text without temporal anchors. In parallel, temporally
grounded captioning couples event descriptions with their locations on the
timeline~\citep{bhosale2026tac2}, and most recently
LongCap~\citep{tian2026longcap} brings fine-grained, timestamped captioning to
hour-scale long recordings. Together, these developments establish audio-conditioned
language modeling as a natural framework for captioning, and point toward a
remaining goal: describing all strata of a long recording, with timestamps
and structure, in a single coherent output.

Dense captioning of real-world audio introduces a distinct structural
requirement. Speech, sound events, and background layers overlap in time, so the model must
attribute, characterize, and localize each of them rather than flatten
everything into a single narrative. Length makes this harder. Recordings of
interest often last tens of minutes. If each window is captioned
independently, speakers and background layers lose continuity across windows.
If the whole recording is fed at once, the context budget is strained and
fine-grained timestamps become harder to resolve. A long-audio captioner
therefore needs both locality, so that timestamps stay accurate, and
globality, so that speakers, scenes, and moods stay coherent over the full
recording.

Captions must also remain faithful to the original recording. In practical applications, the model may hallucinate events that never occurred, omit descriptions of background audio layers, or deviate from the prescribed format expected by downstream systems for parsing. Supervised training alone is often insufficient to effectively prevent these issues, because the desired behavior involves multiple distinct criteria, such as transcription accuracy, speaker attribution, temporal alignment, and background sound coverage, and a single likelihood objective cannot easily account for all of them at once. Therefore, we treat output structure, long audio processing capability, and output faithfulness as important and distinct aspects of system design.

\begin{figure}[htbp]
\centering
\includegraphics[width=\linewidth,embeddedgroup]{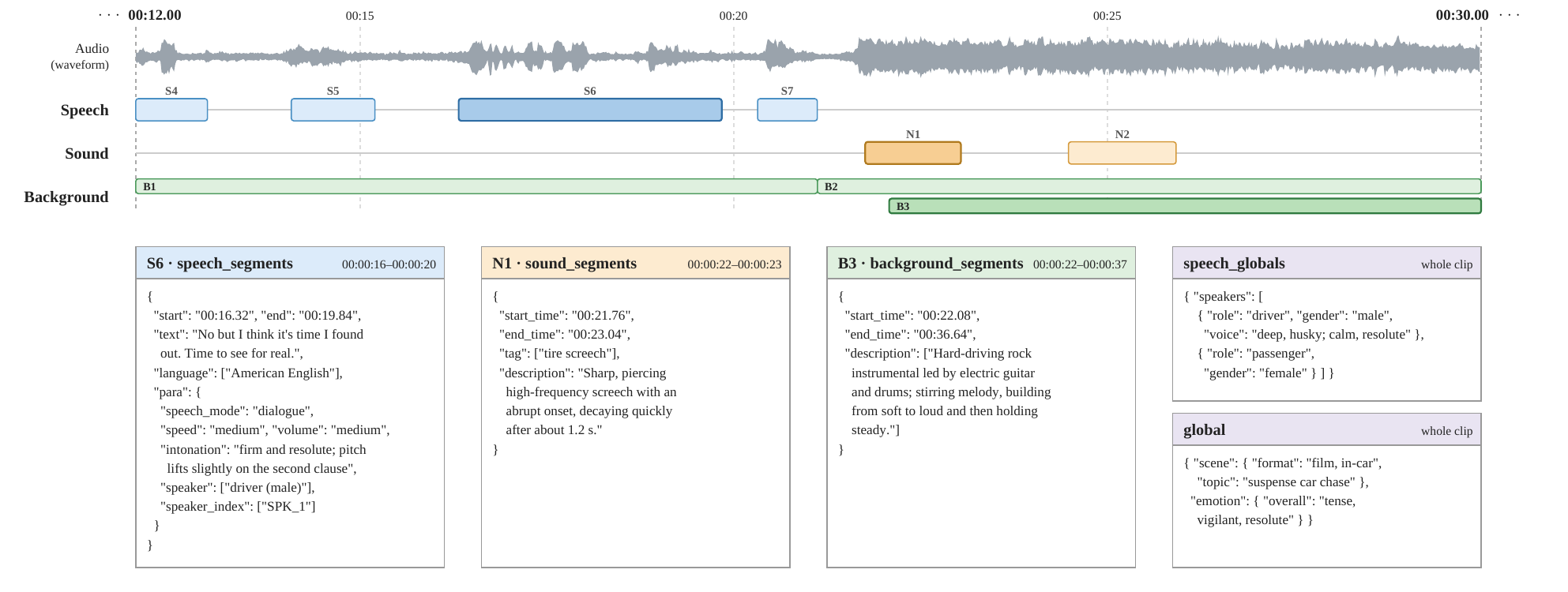}
\caption{Caption fields at the segment and global levels.
The three segment lists share the recording timeline.
The global-level fields summarize its speakers and scene.}
\label{fig:schema}
\end{figure}

We present \textbf{Qwen-Audio-3.1-Captioner}, an audio-language model for
dense structured captioning of long recordings (Figure~\ref{fig:teaser}).
Its JSON output has five fields (Figure~\ref{fig:schema}):
speaker-attributed speech segments with language and paralinguistic attributes,
sound-event segments with tags and acoustic descriptions, background segments
tracking concurrent ambience and music layers, speaker profiles summarizing
voice characteristics, and a global account of scene and mood. All segments
carry fine-grained timestamps. For long recordings, the model generates a
local caption after each audio window. Earlier audio and captions remain in
context, allowing the model to follow speakers and background sounds as the
recording continues. The model is trained in three stages.
Continued pretraining develops speech and sound recognition skills,
supervised fine-tuning brings them into a common caption format, and
group relative policy optimization (GRPO) refines timing, attribution, and
event coverage.

The main contributions of this work are summarized as follows:
\begin{itemize}
\item \textbf{Dense five-key structured captioning.} We define a captioning
schema that jointly covers speaker-attributed transcription with intonation and
non-verbal vocalizations, sound events, overlapping background layers, speaker
profiles, and scene-level summaries, with fine-grained timestamps throughout.
The schema turns captioning from free-form text generation into the production
of a complete, machine-readable account of the recording.
\item \textbf{Interleaved long-audio captioning.} We caption recordings
lasting tens of minutes by interleaving audio windows with their captions in
one growing context. A segment spanning windows is reported once, in the
window where it ends. Both timestamps are relative to the start of that
window, so the segment has a negative local start time. Adding the window
offset to both timestamps places the full interval on the recording timeline.
A final text-only turn produces the speaker profiles and scene summary.
\item \textbf{Multi-head reinforcement learning for faithfulness.} We refine
the model with GRPO using a reward routed over heterogeneous heads, combining
rule-based verifiers for transcription, diarization, and overlap with LLM
judges for the semantic quality of sound and background descriptions, and
shaping terms that penalize uncovered background spans. For valid captions,
we score only the components supported by the available annotations.
\end{itemize}

We evaluate the generated captions on two public-data tasks and three internal
benchmarks. Meeting speech and sound event grounding test whether readers can
recover who spoke when and when a queried sound occurred. The internal benchmarks
assess speech and speaker attributes, descriptions of sound effects and music,
and the quality of the caption across the whole scene.
Figure~\ref{fig:benchmark-radar} compares five systems across these capabilities.

\section{Related Work}
\label{sec:related_work}

\paragraph{Audio captioning datasets and models.}
Automated audio captioning maps an acoustic recording to a natural-language description of its audible content.
AudioCaps~\citep{kim2019audiocaps} and Clotho~\citep{drossos2020clotho} provide human-written descriptions of short recordings and establish resources for learning and evaluating this mapping.
Subsequent work expands the availability and detail of paired audio--text data: WavCaps~\citep{mei2024wavcaps} uses language-model-assisted processing to turn noisy source descriptions into captions, while AudioSetCaps~\citep{bai2025audiosetcaps} uses audio-language models to extract detailed acoustic information for synthetic caption generation.
At the model level, EnCLAP~\citep{kim2024enclap} combines neural audio codec sequences with a global audio--text embedding and a pretrained text decoder, bringing local acoustic representations and global semantic information into caption generation.
These developments provide data and modeling foundations for describing acoustic scenes.
The scope considered in this report additionally includes speaker diarization, speaker-attributed transcription, and the localization of individual sound events within a recording.

\paragraph{General-purpose audio and multimodal language models.}
Audio captioning is also studied within models that address multiple auditory tasks through a language interface.
Qwen-Audio~\citep{chu2023qwenaudio} and SALMONN~\citep{tang2024salmonn} cover speech, environmental sounds, and music, connecting acoustic perception with language generation.
Qwen2-Audio~\citep{chu2024qwen2audio} develops instruction-following audio analysis and voice interaction, allowing users to specify the information to extract from an audio input.
Qwen3-Omni~\citep{xu2025qwen3omni} extends this direction to a unified multimodal model and also introduces Qwen3-Omni-30B-A3B-Captioner, a dedicated variant for detailed audio descriptions.
More recent general-purpose systems include Qwen3.8-Omni-Flash~\citep{qwenteam2026qwen38omni}, which studies native multimodal understanding and agentic tasks, as well as Gemini~3.7 Flash~\citep{googledeepmind2026gemini37flash} and Doubao Seed~2.1 Lite~\citep{volcengine2026seed21lite}, whose official documentation includes audio understanding among their supported capabilities.
These works motivate comparisons with both dedicated captioners and general multimodal assistants.
For Qwen-Audio-3.1-Captioner, the relevant question is how accurately descriptions preserve speech content, source-specific attributes, and background acoustic events.

\paragraph{Timestamped and long-form audio captioning.}
Timestamped captioning makes the temporal organization of an acoustic scene part of the generated description.
TAC2~\citep{bhosale2026tac2} formulates this task as composable instruction--input--output functions, allowing prior descriptions or external transcripts to become inputs to subsequent captioning calls.
Its supervision combines time-aligned outputs from specialist teachers, and its structured descriptions cover both sound events and speakers.
This formulation supports refining a description through successive calls as well as generating it in a single pass.
LongCap~\citep{tian2026longcap} focuses on extending timestamped description to long recordings through chunk-wise processing.
It interleaves audio chunks with structured captions, retains preceding context, and uses chunk-relative timestamps to support continued generation across a recording.
The accompanying LongCapBench evaluates short and long recordings and distinguishes timeline alignment, event granularity, and semantic agreement.
TAC2 and LongCap thus address complementary aspects of detailed description: compositional control over the output and continuity over extended audio, respectively.
They are closely related to the report's interest in describing who or what is audible together with when it occurs.

\paragraph{Temporal grounding and fine-grained evaluation.}
Temporal grounding complements caption generation by locating the audio intervals associated with a supplied textual description.
Xu et al.~\citep{xu2021texttoaudiogrounding} introduce text-to-audio grounding and the AudioGrounding dataset, linking captioned sound events to their timestamps.
TACOS~\citep{primus2025tacos} supplies temporally aligned free-text annotations and studies frame-wise contrastive learning to align descriptions with regions of a recording.
More recently, TAG-Bench~\citep{dai2026tagbench} evaluates whether large audio language models can return every interval matching a natural-language query, including queries with multiple disjoint occurrences.
These formulations distinguish identifying an event from predicting its boundaries and recovering all of its occurrences.
They also make clear why semantic caption quality and temporal localization should be assessed separately.
Accordingly, this report considers speaker-attributed transcription, acoustic and speaker attributes, event ordering, and single- or multiple-interval localization as complementary dimensions of audio description, alongside the quality of the overall scene caption.

\section{Methods}
\label{sec:methods}

Qwen-Audio-3.1-Captioner represents an acoustic scene at two time scales.
Three segment lists describe utterances, sound effects and background audio
at their own start and end times. Two recording-level fields summarize the
speakers and scene. Sections~\ref{sec:model}-\ref{sec:interleaved-segments} explain the model architecture, caption format design, and the interleaved segments for long audio captioning.

\subsection{Model architecture}
\label{sec:model}

\begin{figure}[htbp]
\centering
\includegraphics[width=\linewidth,embeddedgroup]{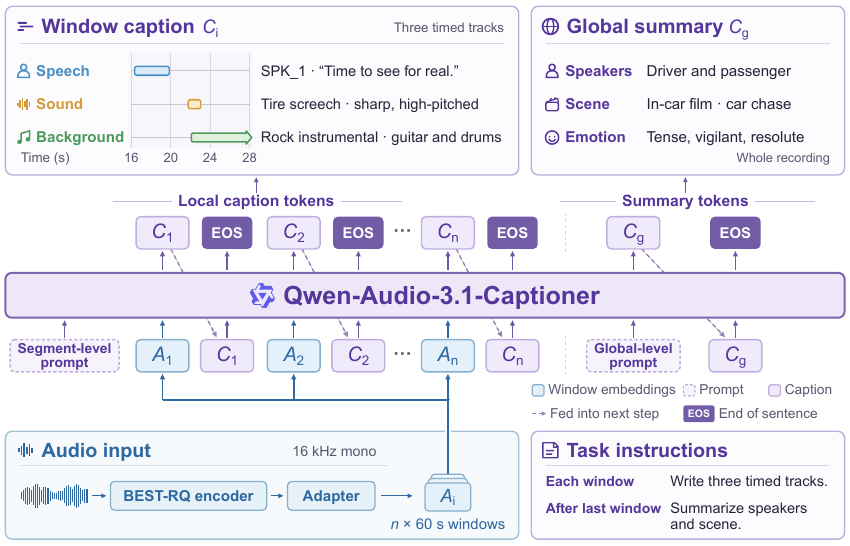}
\caption{Architecture and caption generation in Qwen-Audio-3.1-Captioner.
We split the input audio into \(n\) consecutive 60-second windows, allowing the final window to vary in length.
The encoder and adapter map each window
\(i\) to its own sequence of embeddings \(A_i\). The decoder generates
a local caption \(C_i\) after each \(A_i\) and a recording-level summary
\(C_g\) after the final prompt.}
\label{fig:architecture}
\end{figure}

Qwen-Audio-3.1-Base is a pretrained audio-language model in which an adapter
connects a BEST-RQ audio encoder to a mixture-of-experts language decoder. We build
Qwen-Audio-3.1-Captioner on this base to generate timestamped descriptions of
speech, sound effects, and background audio in long recordings
(Figure~\ref{fig:architecture}).

For each audio window, the front end converts the 16\,kHz waveform into
128-dimensional log-Mel features at 100 frames per second. The Transformer
encoder, pretrained with BEST-RQ-style self-supervision~\citep{chiu2022self}, downsamples the
feature sequence by a factor of four and processes it with block-causal
attention. The adapter concatenates each group of four consecutive encoder
frames and projects the result into the decoder's embedding space with a
two-layer feed-forward network, yielding 6.25 audio embeddings per second.

These audio embeddings replace placeholder tokens in the decoder input.
The decoder combines linear and full attention and generates captions
autoregressively through a single language-model head.

\subsection{Caption format}

Qwen-Audio-3.1-Captioner describes a recording with a single JSON object
containing five fields, grouped into segment-level and global-level
captions. The three segment-level fields are lists of timestamped segments
with independent boundaries (Figure~\ref{fig:schema}); all timestamps share
one clock and are reported at a granularity of 160\,ms.

\begin{itemize}
\item \textbf{\texttt{speech\_segments}} records utterance boundaries,
transcripts, and speaker identities, with recording-local speaker indices
that stay consistent across the recording. Each utterance carries
paralinguistic attributes: language or dialect, mode of speaking, speed,
volume, and a free-text description of intonation and emotional tone.
Non-verbal vocalizations such as laughter, sighs, and gasps are annotated in
place, and brief interjections that overlap a longer utterance can be nested
within it rather than forcing an artificial segment split.
\item \textbf{\texttt{sound\_segments}} locates discrete acoustic events,
each with one or more category tags and a short description of its acoustic
character, such as onset, decay, and prominence.
\item \textbf{\texttt{background\_segments}} describes sustained sounds,
including ambience and music, as layers that persist under the foreground.
Background layers may themselves overlap, so concurrent activity, for example
dialogue over music over room tone, is represented without conflation.
\end{itemize}

The two global-level fields are generated once per recording.

\begin{itemize}
\item \textbf{\texttt{speech\_globals}} lists the speakers with their
roles, demographic attributes, and voice characteristics, linked back to the
per-utterance speaker indices.
\item \textbf{\texttt{global}} describes the scene, including its format,
topic, and style, and summarizes the emotional arc of the recording.
\end{itemize}

Because the output is plain JSON with a fixed set of keys, downstream systems
can parse it directly, index segments by time, or select individual tracks
without any post-hoc text processing.

\subsection{Interleaved segments captioning}
\label{sec:interleaved-segments}

For long audio recordings, audio windows and caption responses are interleaved in a
single growing context. The recording is split into consecutive 60-second
windows, with a final short remainder merged into the preceding window. The
session is organized as a multi-turn exchange: each turn supplies one audio
window, and the decoder answers with the local caption for that window before
the next window is given. The captioning instruction and the output protocol
are stated once, in the first turn. For each subsequent audio window, the
model receives only the new audio. Because
earlier windows and their captions remain in context, the decoder can keep
speaker indices consistent, carry background layers across window boundaries,
and resolve references that span windows, while each local caption is
produced close to its audio.

Within a window, all timestamps are expressed relative to the window start,
which keeps them short and accurate regardless of how deep into the recording
the window lies. A segment is reported in the window in which it ends; if it
began in an earlier window, its start time is simply negative. This
convention ensures that every event is reported exactly once and that events
crossing a window boundary are preserved rather than truncated. When the
per-window captions are merged, each window's offset is added back to its
timestamps, recovering a recording-level timeline.

After the last audio window, a final text-only turn prompts the model for the
global-level fields: the speaker inventory in \texttt{speech\_globals} and
the scene and emotion summary in \texttt{global}. Deferring these fields to
the end lets them be conditioned on the entire recording rather than on any
single window. The same windowing, turn structure, and timestamp conventions
are used during training and inference, so the model is never asked to
operate under a regime it has not been trained on.

\section{Training}
\label{sec:training}

We train the decoder in three stages to produce the multi-track captions
described in Section~\ref{sec:methods}. Continued pretraining (CPT) develops
the skills needed to transcribe speech, track who speaks when, and identify
and locate other sounds. Supervised fine-tuning (SFT) teaches the decoder to
combine these skills in one caption, first following instructions tailored
to the fields each collection annotates and then following a common
captioning instruction. The token-level objective used in SFT gives only
an indirect measure of errors in timing, attribution and event coverage.
In the final stage, we use reinforcement learning with group relative policy
optimization (GRPO) to reward captions for attributing speech to the correct
speakers and capturing the sounds of the recording at the times they occur.

\subsection{Continued pretraining}
\label{sec:cpt}
We start from Qwen-Audio-3.1-Base, a pretrained audio-language model.
CPT combines two speech tasks, automatic speech recognition (ASR) and
speaker diarization (SD), with captioning on a shared timeline. ASR supplies a
transcript of what was said. SD supplies the intervals during which
each speaker was active. Some tasks also pair each speaker's interval with
the corresponding transcript. The training mixture includes interleaved
captioning, general audio understanding, music and text tasks.

The captioning curriculum varies the scope and order of the requested
tracks. Speech-only captions focus on utterances and their speakers.
Other instructions request sound effects and background together, or all
three tracks on the same timeline. For some complete captions, the
instruction specifies a shuffled track order. Following that order changes
the sequence in which the model writes the tracks while preserving each
event's identity and times.

\subsection{Supervised fine-tuning}
\label{sec:sft}
CPT develops the ability to transcribe speech, track speakers and locate
other sounds. Combining these skills in one caption is complicated by
differences in which fields each collection annotates and how it represents
them. SFT first pairs each target with an instruction specifying its
fields, then brings the captioning tasks into a common format.

\paragraph{Training with different field sets.}
First-stage instructions specify which fields to produce and how to express
them. Across collections, speech boundaries, words
and speaker identities can be accompanied by sound-event tags, speaking
mode or phonetic transcription. Speaking rate and volume may use free text
or a fixed vocabulary. Speech recognition, diarization,
general audio understanding, music and text tasks also contribute at this
stage.

\paragraph{A common captioning instruction.}
In the second stage, we train the decoder to follow a common instruction
and produce captions in the same compact format across collections.
Training examples include meeting and overlapping speech, speech mixed with
music or other sounds, and multi-track film, television and dialect recordings.

\begin{samepage}
\subsection{Reinforcement learning with caption-level rewards}
\label{sec:rl}
SFT brings speech, effects and background into a common caption, but its
token-level objective measures the likelihood of one reference wording.
That likelihood is an indirect measure of how faithfully a caption
represents the recording. Moving the end of a speaker's turn can erase
several seconds of speech. Conversely, rephrasing a sound description can
preserve both the event and its timing. We therefore use
group relative policy optimization (GRPO)~\citep{shao2024deepseekmath}
to favor captions that recover the annotated content, attribute it
correctly and locate it in time.
\par
\end{samepage}

\paragraph{Comparing captions of the same recording.}
Given one recording and instruction, we sample eight captions (rollouts).
To compare them, we assemble each rollout's window-level segments on the
recording timeline and include its final speaker profiles and scene
summary. An incomplete or malformed caption, including one with invalid
timestamps, receives the minimum reward. We score each valid caption on
the aspects the reference can establish. For example, when a recording
is labeled only for its primary language, that label supplies the entire
content reward. With speaker times and transcripts, we can also judge
which words the caption assigns to each speaker and when they were spoken.

Each comparison contributes an error \(e_{ih}\), clipped to \([0,100]\),
for term \(h\) and rollout \(i\). We average these errors over the
applicable terms \(\mathcal H_i\) using weights \(w_h\). We convert the
average \(E_i\) to a reward by multiplying it by a negative constant and
applying any additional penalties. The total reward \(R_i\) for a valid
caption is always higher than the invalid-caption score.
Writing \(\bar R\) and \(s_R\) for the mean and standard deviation of the eight
total rewards, the aggregate error and group-relative advantage are
\begin{equation}
\label{eq:caption-update}
 E_i=\frac{\sum_{h\in\mathcal H_i}w_h e_{ih}}{\sum_{h\in\mathcal H_i}w_h},
 \qquad
 A_i=\frac{R_i-\bar R}{s_R+\epsilon}.
\end{equation}
Here \(\epsilon>0\) stabilizes the normalization. A caption with an
above-average total reward receives a positive advantage in the clipped
policy update, which applies \(A_i\) to its generated tokens across all turns.

To define the errors that determine this preference, we follow the
structure of the caption. The speech track ties words to speakers and
their activity intervals. Diarization error rate (DER) measures
missed, spurious and misattributed speaker time over the recording.
Time-constrained minimum-permutation word error rate (tcpWER) scores
words under the best speaker assignment and constrains their alignment in
time. On meeting and overlapping-speech recordings we also score the
time during which speakers talk together. More detailed references let
us check whether age and gender describe the right speaker and whether
speaking mode, rate, volume and dialect agree with the labeled passages.
To account for what the transcript leaves out, we match nonverbal
vocalizations by category and time. Where singing or rap has annotated
lyrics, we penalize passages with insufficient time coverage or lyric-token recall.

For effects and background, the question is whether the caption accounts
for each occurrence of a sound. We compare descriptions by meaning and
score both missed events and missed duration. Sound-effect precision also
penalizes matched effects that extend too far in time and descriptions
that explicitly contradict the reference. For sustained music or ambience,
even a caption with high overall coverage may leave a long stretch
unreported. The background reward therefore also measures the longest
continuous omission. Table~\ref{tab:active-rewards} lists the components.

\begin{figure}[htbp]
\centering
\includegraphics[width=\linewidth]{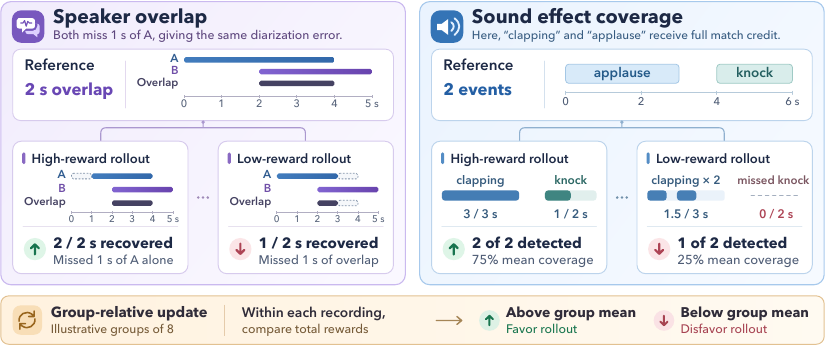}
\caption{Each panel shows one reference and two of eight illustrative
rollouts. Left, both miss one second of speaker~A. Right, the fractions
give covered and reference duration for each effect. The panels show
component scores. Arrows indicate the update direction for total rewards
above or below the group mean.}
\label{fig:reward-design}
\end{figure}

We use two examples in Figure~\ref{fig:reward-design} to show which
differences between captions our rewards capture. In the first, two
captions have the same DER but recover different amounts of overlapping
speech. In the second, we match sound descriptions by meaning, then score
which events each caption detects and how much of each event it covers.

\FloatBarrier

\paragraph{How accurately does the caption locate overlapping speech?}
DER assigns the same cost to one second of missed speaker activity during
solo and simultaneous speech. To score simultaneous speech directly, let
\(O\) be the union of all intervals in which the reference marks at least
two distinct speakers as active. Let \(\widehat O\) be the union of the
intervals in which the generated caption marks at least two distinct
speakers as active. Their intersection gives the recovered overlap.
With \(|\cdot|\) denoting duration, the metrics for nonempty sets are
\begin{equation}
\label{eq:overlap}
 \begin{gathered}
 \mathrm{recall}=\frac{|O\cap\widehat O|}{|O|},\qquad
 \mathrm{precision}=\frac{|O\cap\widehat O|}{|\widehat O|},\\[2pt]
 e_{\mathrm{overlap}}=100\bigl[\lambda(1-\mathrm{recall})
 +(1-\lambda)(1-\mathrm{precision})\bigr].
 \end{gathered}
\end{equation}
Here \(\lambda\in(0,1)\) weights the fraction of reference overlap missed
by the caption, and \(1-\lambda\) weights the fraction of predicted
overlap unsupported by the reference. In Figure~\ref{fig:reward-design}
(left), both captions miss one second of speaker~A and incur the same DER.
The first misses A during solo speech and preserves both seconds of
overlap. The second misses A while B is speaking, so recall falls from
100\% to 50\% at the same 100\% precision.

\paragraph{Which sound events did the caption recover?}
To measure coverage, a text judge first matches descriptions that overlap
in time on the same track. For each reference event \(j\), the semantic
credit \(c_j\) is full for equivalent wording, partial for broader or
related descriptions, and zero for a missing or contradictory description.
Let \(I_j\) be its reference interval and \(U_j\) the union of matched
predicted intervals. Then \(d_j=|I_j\cap U_j|\) is the covered duration.
For \(N>0\) reference effects we compute event-averaged coverage \(C\),
duration-weighted coverage \(D\), and the two errors
\begin{equation}
\label{eq:event-coverage}
 \begin{alignedat}{2}
 C & = \frac{1}{N}\sum_{j=1}^N \frac{c_j d_j}{|I_j|}, \qquad&
 D & = \frac{\sum_{j=1}^N c_j d_j}{\sum_{j=1}^N |I_j|},\\[3pt]
 e_{\mathrm{count}} & = 100\,\frac{N_{\mathrm{miss}}}{N}, &
 e_{\mathrm{recall}} & = 100\min\{1,\,(1-C)+\alpha(1-D)\},
 \end{alignedat}
\end{equation}
where \(N_{\mathrm{miss}}\) is the number of reference events with \(c_j=0\)
or \(d_j=0\), and \(\alpha>0\) weights the uncredited fraction of reference duration.

In Figure~\ref{fig:reward-design} (right), \emph{clapping} matches
\emph{applause}. The first caption detects both effects
(\(e_{\mathrm{count}}=0\)), covering all 3\,s of applause and 1 of 2\,s
of knocking. Thus \(C=(1+1/2)/2=75\%\), \(D=4/5=80\%\), and
\(e_{\mathrm{recall}}=\min\{100,25+20\alpha\}\).
The second caption covers only 1.5\,s of applause across two fragments
and misses the knock. Its coverage falls to \(C=(1/2+0)/2=25\%\) and
\(D=1.5/5=30\%\). Both training errors are higher, with
\(e_{\mathrm{count}}=50\) and \(e_{\mathrm{recall}}=\min\{100,75+70\alpha\}\).

Section~\ref{sec:reward-check} compares the captions generated before and
after GRPO on speaker timing and attribution, overlap recovery, and sound
event detection and localization.

\section{Experiments}
\subsection{Benchmarks and metrics}
\label{sec:bench}

We evaluate captions on five benchmarks. Two public benchmarks
assess meeting speaker diarization and sound event grounding. Three internal
benchmarks assess speech and speaker attribute identification, sound effects
and music understanding, and general audio understanding. Table~\ref{tab:main}
reports the unweighted mean of the five benchmark scores as Overall.

\paragraph{Meeting Speaker Diarization.} On Mandarin AISHELL-4 and English
AMI~\citep{aishell4,ami}, diarization error rate (DER) measures who spoke
when, and concatenated minimum-permutation word error rate (cpWER) measures
how accurately speech is transcribed and attributed to speakers. We subtract
the mean of the four corpus-level error percentages from 100, with a minimum
score of zero.

\paragraph{Sound Event Grounding.} On SpotSound-Bench~\citep{spotsound}, the
model captions each recording before a sound is queried. To score its location,
we compute temporal intersection over union (IoU) between the union of matching
caption intervals and the union of reference intervals. The benchmark score is
mean IoU (mIoU) across all 400 queries, in percent. We also report mIoU by
query type (one or multiple reference intervals) and the percentages reaching
IoU thresholds of 0.3 and 0.5 (R1@0.3 and R1@0.5).

\paragraph{Speech and Speaker Attribute Identification.} Our internal speech
test set has labeled subsets for language, Chinese dialect, speaker gender,
and age group. We measure identification accuracy on parseable outputs in
each subset and average the four percentage accuracies with equal weight.

\paragraph{Sound Effects and Music Understanding.} On an internal set of
142 film and television clips, we grade descriptions of music, other sounds,
and the overall scene. Each reference event receives the best semantic grade
(0, 1, 3, or 5) among overlapping caption segments, or zero if none overlap.
We average event grades separately for music and other sounds. A third grade
covers the scene description and its labels. The benchmark score is 20 times
the mean of these three grades.

\paragraph{General Audio Understanding.} A separate internal set of 50 film
and television clips has reviewed references for speech, local sound effects,
and background audio. For speech, we subtract the mean of the Chinese
character and English word error percentages from 100 and floor the result at
zero. Local-effects F1 measures how precisely and completely the caption
identifies short sound effects. The background score is the mean credit on
questions about acoustic features, changes over time, and event order, scaled
by 100. We give the speech score, local-effects F1 (in percent), and background
score equal weight in the benchmark mean.

We select the reported checkpoint by its five-benchmark mean.
Figure~\ref{fig:benchmark-radar} shows each metric relative to its best score,
converting DER and cpWER to $100-\mathrm{error}$ before normalization.
Appendix~\ref{sec:scoring} gives scoring details and the paired comparison protocol.

\subsection{Systems and caption generation}
\label{sec:setup}

All five systems in the main comparison generate captions from audio alone.
Qwen-Audio-3.1-Captioner uses greedy decoding over successive
60-second windows (Section~\ref{sec:interleaved-segments}). We add each
window's start time to its local timestamps to place all segments on the
recording timeline.

The four captioning baselines comprise one specialized timestamped audio captioner and
three general-purpose audio APIs. For LongCap-35B-A3B~\citep{tian2026longcap},
we combine its captioning and diarization outputs. We give all three APIs
(Doubao Seed~2.1 Lite, Gemini-3.7-Flash and Qwen3.8-Omni-Flash) the full recording
and the same structured captioning prompt.

For the Meeting Speaker Diarization benchmark, we include two specialist baselines,
MOSS-Transcribe-Diarize
0.9B~\citep{yu2026mosstranscribe} and VibeVoice-ASR 7B~\citep{peng2026vibevoiceasr}.
Both transcribe speech and assign a speaker and time interval to each turn.
We compare their transcripts with the speech track of our captions on
AISHELL-4 and AMI-SDM using DER and cpWER.

\subsection{Results}
\label{sec:results}

Table~\ref{tab:main} compares Qwen-Audio-3.1-Captioner with the four
baselines across five audio-only benchmarks. Our model ranks first on
each benchmark and on 13 of the 18 component metrics. Its mean score is
72.22, compared with 62.25 for the strongest baseline, Doubao Seed~2.1 Lite.

\begin{table}[!ht]
\centering
\caption{Audio-only captioning results on five benchmarks. For each benchmark,
the row with a bold label gives its summary score. The indented rows below
report individual metrics or scores on subsets of that benchmark.
Overall is the unweighted mean of the five benchmark scores. Arrows indicate
whether higher or lower is better. Within each row, the best value is bold
and the second best is underlined. Tied values share the same rank.}
\label{tab:main}
\small\setlength{\tabcolsep}{2.8pt}
\begin{tabular*}{\linewidth}{@{\extracolsep{\fill}}llrrrrr@{}}
\toprule
Benchmark or metric & Source & \shortstack[r]{Seed\\2.1 Lite} & \shortstack[r]{Gemini\\3.7-Flash}
 & \shortstack[r]{Qwen3.8\\Omni-Flash} & \shortstack[r]{LongCap\\35B-A3B} & \textbf{\shortstack[r]{Qwen-Audio-3.1-\\Captioner (Ours)}} \\
\midrule
\textbf{Meeting Speaker Diarization} $\uparrow$ & {\footnotesize\itshape Public} & 65.22 & 68.62 & 72.09 & \underline{84.77} & \textbf{85.96} \\
\quad AISHELL-4 DER (\%) $\downarrow$   &  & 21.63 & 17.37 & 14.35 & \underline{7.46} & \textbf{5.52} \\
\quad AISHELL-4 cpWER (\%) $\downarrow$ &  & 25.58 & 30.06 & 25.41 & \underline{18.00} & \textbf{15.74} \\
\quad AMI DER (\%) $\downarrow$          &  & 46.37 & 36.81 & 33.09 & \underline{14.54} & \textbf{13.32} \\
\quad AMI cpWER (\%) $\downarrow$        &  & 45.53 & 41.29 & 38.80 & \textbf{20.91} & \underline{21.57} \\
\midrule
\textbf{Sound Event Grounding} & & & & & & \\[-1pt]
\textbf{SpotSound-Bench mIoU (\%)} $\uparrow$ & {\footnotesize\itshape Public} & \underline{35.16} & 26.71 & 22.42 & 33.85 & \textbf{45.76} \\
\quad Single interval, mIoU (\%) $\uparrow$ &  & \underline{37.70} & 27.98 & 24.87 & 33.92 & \textbf{47.73} \\
\quad Multiple intervals, mIoU (\%) $\uparrow$ &  & 30.88 & 24.58 & 18.30 & \underline{33.74} & \textbf{42.45} \\
\quad R1@0.3 (\%) $\uparrow$ &  & \underline{48.25} & 38.00 & 29.25 & 46.50 & \textbf{61.50} \\
\quad R1@0.5 (\%) $\uparrow$ &  & \underline{35.25} & 24.50 & 22.00 & \underline{35.25} & \textbf{49.25} \\
\midrule
\shortstack[l]{\textbf{Speech and Speaker}\\\textbf{Attribute Identification}} $\uparrow$ & {\footnotesize\itshape Internal} & 80.92 & \underline{81.71} & 78.40 & 69.44 & \textbf{88.53} \\
\quad Language accuracy (\%) $\uparrow$ &  & 94.32 & \textbf{98.86} & 94.32 & 94.32 & \underline{96.59} \\
\quad Dialect accuracy (\%) $\uparrow$  &  & 61.42 & 51.97 & \underline{69.29} & 48.44 & \textbf{69.53} \\
\quad Gender accuracy (\%) $\uparrow$   &  & 97.96 & 96.00 & 90.00 & \textbf{100.00} & \underline{98.00} \\
\quad Age accuracy (\%) $\uparrow$      &  & 70.00 & \underline{80.00} & 60.00 & 35.00 & \textbf{90.00} \\
\midrule
\shortstack[l]{\textbf{Sound Effects and}\\\textbf{Music Understanding}} $\uparrow$ & {\footnotesize\itshape Internal} & 60.61 & \underline{67.97} & 59.74 & 42.64 & \textbf{70.87} \\
\quad Music grade $\uparrow$         &  & 3.120 & \underline{4.012} & 3.000 & 3.656 & \textbf{4.251} \\
\quad Other-sound grade $\uparrow$   &  & \underline{2.679} & 2.377 & 2.317 & 1.456 & \textbf{3.403} \\
\quad Overall-scene grade $\uparrow$ &  & 3.292 & \textbf{3.807} & \underline{3.645} & 1.284 & 2.977 \\
\midrule
\textbf{General Audio Understanding} $\uparrow$ & {\footnotesize\itshape Internal} & \underline{69.33} & 61.82 & 56.29 & 57.87 & \textbf{69.98} \\
\quad Speech score $\uparrow$           &  & \textbf{89.07} & 86.93 & 78.52 & 87.05 & \underline{88.16} \\
\quad Local-effects F1 (\%) $\uparrow$  &  & \underline{63.66} & 50.22 & 44.60 & 39.62 & \textbf{65.02} \\
\quad Background score $\uparrow$       &  & \underline{55.27} & 48.32 & 45.76 & 46.93 & \textbf{56.77} \\
\midrule
\textbf{Overall} $\uparrow$ &  & \underline{62.25} & 61.37 & 57.79 & 57.71 & \textbf{72.22} \\
\bottomrule
\end{tabular*}
\end{table}

\paragraph{Speech content and attribution.}
Among the five captioning systems in Table~\ref{tab:main}, our model has
the highest combined meeting score (85.96), the lowest DER on both
AISHELL-4 and AMI, and the lowest cpWER on AISHELL-4.
On Speech and Speaker Attribute Identification, our
model ranks first overall (88.53) and achieves the highest accuracy for both
Chinese dialect identification (69.53\%) and speaker age-group classification
(90.00\%).

\paragraph{Comparison with specialist systems.}
Table~\ref{tab:meeting-specialists} compares our captioner with the two speech
specialists on the Meeting Speaker Diarization benchmark. Our model has the highest overall
score (85.96) and the lowest DER on AMI-SDM (13.32\%), 3.53 percentage
points below MOSS. MOSS has the lowest cpWER on both corpora.

\begin{table}[!ht]
\centering
\caption{Meeting speaker diarization and speaker-attributed transcription on
AISHELL-4 and AMI-SDM. The benchmark score is 100 minus the mean of the four
error rates listed below it. Bold and underlined values mark the best and
second-best scores in each row, respectively.}
\label{tab:meeting-specialists}
\small
\setlength{\tabcolsep}{3pt}
\begin{tabular*}{\linewidth}{@{\extracolsep{\fill}}lrrr@{}}
\toprule
Benchmark or metric & \shortstack[r]{MOSS-Transcribe-Diarize\\0.9B}
& \shortstack[r]{VibeVoice-ASR\\7B}
& \textbf{\shortstack[r]{Qwen-Audio-3.1-\\Captioner (Ours)}} \\
\midrule
\textbf{Meeting Speaker Diarization} $\uparrow$ & \underline{85.45} & 79.35 & \textbf{85.96} \\
\quad AISHELL-4 DER (\%) $\downarrow$   & \textbf{5.46}  & 10.13 & \underline{5.52} \\
\quad AISHELL-4 cpWER (\%) $\downarrow$ & \textbf{15.22} & 24.10 & \underline{15.74} \\
\quad AMI-SDM DER (\%) $\downarrow$     & \underline{16.85} & 20.31 & \textbf{13.32} \\
\quad AMI-SDM cpWER (\%) $\downarrow$   & \textbf{20.67} & 28.06 & \underline{21.57} \\
\bottomrule
\end{tabular*}
\end{table}

\paragraph{Locating sounds from captions.}
SpotSound-Bench gives the largest margin over the best baseline on an individual
benchmark. The captioner reaches 45.76\% mIoU and Doubao Seed~2.1 Lite reaches 35.16\%, a
paired difference of 10.60 percentage points (95\% recording-level bootstrap
interval, 6.94 to 14.25).

Our captioner leads on both single-interval and multiple-interval queries
(47.73\% and 42.45\% mIoU, respectively). All five systems score lower on
queries with multiple reference intervals. The metric compares the union of the recovered
intervals with the union of the references. Both missing a recurrence and
extending a prediction beyond the sound can reduce the score.

\paragraph{Local events and the whole scene.}
On Sound Effects and Music Understanding, our captioner ranks first overall (70.87)
and earns the highest grades for descriptions of music (4.251) and other
sounds (3.403). On General Audio Understanding, it scores 69.98 overall, 0.65 points above the
strongest baseline. It leads on local-effects F1 (65.02\%) and the
background score (56.77).

\FloatBarrier
\subsection{Effect of the GRPO Stage}
\label{sec:reward-check}
To measure what GRPO adds after supervised fine-tuning, we evaluate the final
SFT checkpoint and the model obtained by continuing training with the full
caption-level reward (Section~\ref{sec:rl}). Both models caption the same
recordings with the same instruction and greedy decoding. Table~\ref{tab:training-comparisons}
tracks changes in speaker activity, sound event detection and temporal
localization. For meetings, we use the excerpts that pass the scoring filters
for both models (Appendix~\ref{sec:scoring}).

\begin{table}[htbp]
\centering
\caption{Speaker activity and sound event measures before and after GRPO.
Scores are percentages. Change is the difference from SFT only, in percentage
points, with a paired 95\% bootstrap interval where available.
Bold marks the better score in each row.}
\label{tab:training-comparisons}
\small\setlength{\tabcolsep}{3pt}
\begin{tabular*}{\linewidth}{@{\extracolsep{\fill}}lrrrl@{}}
\toprule
Measure & SFT only & SFT + GRPO & Change & 95\% interval \\
\midrule
\multicolumn{5}{@{}l}{\textbf{AISHELL-4} \enspace 201 meeting excerpts}\\
Diarization error rate $\downarrow$ & 6.84 & \textbf{5.52} & $-1.32$ & \multicolumn{1}{c}{--} \\
Overlap recall $\uparrow$ & 63.47 & \textbf{76.80} & $+13.33$ & $[11.55,15.72]$ \\
Overlap precision $\uparrow$ & \textbf{62.99} & 62.39 & $-0.60$ & $[-3.22,2.42]$ \\
\addlinespace[3pt]
\multicolumn{5}{@{}l}{\textbf{AMI} \enspace 149 meeting excerpts}\\
Diarization error rate $\downarrow$ & 17.76 & \textbf{13.42} & $-4.34$ & \multicolumn{1}{c}{--} \\
Overlap recall $\uparrow$ & 54.33 & \textbf{61.40} & $+7.06$ & $[5.24,8.81]$ \\
Overlap precision $\uparrow$ & \textbf{92.75} & 92.21 & $-0.54$ & $[-0.90,-0.14]$ \\
\midrule
\multicolumn{5}{@{}l}{\textbf{Sound Effects and Music Understanding}}\\
Music hit rate $\uparrow$ & 89.96 & \textbf{92.66} & $+2.70$ & $[-1.40,7.22]$ \\
Other-sound hit rate $\uparrow$ & 58.39 & \textbf{71.71} & $+13.32$ & $[9.85,17.35]$ \\
\addlinespace[3pt]
\multicolumn{5}{@{}l}{\textbf{Sound Event Grounding}}\\
SpotSound-Bench mIoU $\uparrow$ & 43.00 & \textbf{45.76} & $+2.76$ & $[0.14,5.32]$ \\
\bottomrule
\end{tabular*}
\end{table}

\paragraph{Speaker activity and overlap.}
After GRPO, DER falls by 1.32 percentage points on AISHELL-4 and 4.34 on AMI.
Speaker-attributed transcription also improves on these excerpts, with cpWER
falling from 16.52\% to 15.74\% on AISHELL-4 and from 24.39\% to 21.65\% on AMI.
Overlap recall, the fraction of reference overlap time recovered by the captions,
rises by 13.33 and 7.06 points, respectively. Overlap precision
falls by less than one point on each corpus. The paired interval for this
change includes zero on AISHELL-4 and lies below zero on AMI.

\paragraph{Sound event detection and localization.}
On Sound Effects and Music Understanding, a reference event counts as a hit
when a predicted segment overlaps it in time and its description earns a
semantic grade of at least 3 out of 5. After GRPO, the hit rate for non-musical
events, including foreground effects and background sounds, rises from
58.39\% to 71.71\%. The music hit rate rises by 2.70 points, with a paired
interval that includes zero. On the 400 SpotSound-Bench queries, mean temporal
IoU between the intervals recovered from the captions and the reference
intervals rises from 43.00\% to 45.76\%.

\FloatBarrier
\section{Conclusion}
\label{sec:conclusion}

In this work, we present Qwen-Audio-3.1-Captioner, an audio-language model
for dense, fine-grained, and structured captioning of long recordings. Its captions place
speaker-attributed speech, sound events, and background layers on a shared
timeline and summarize the speakers, scene, and mood of the recording as a
whole. The model interleaves audio windows with their captions so that an
utterance or sound spanning several windows can be reported once with its full
interval. After continued pretraining and supervised fine-tuning, we refine
the model with a multi-head GRPO reward that combines rule-based checks on
transcription, speaker attribution, and overlap with language-model judgments
of sound and background descriptions.

Our model outperformed all four captioning baselines on the summary score for each of
the five audio-only benchmarks. Its mean score was 72.22, compared with
62.25 for the strongest baseline overall. Among these five captioning systems,
our model had the lowest diarization error rate on both AISHELL-4 and AMI.
The largest margin was on SpotSound-Bench, where the system must locate
a queried sound using a caption generated before the query is known. Our
captions achieved 45.76\% mean temporal IoU, 10.60 percentage points above
the best baseline. After the GRPO stage, the model recovers a larger fraction
of overlapping speech in meetings and detects more non-musical sound events
in film and television clips than it did after SFT alone.
The benchmarks cover recordings up to four minutes long,
leaving open how reliably the model tracks returning speakers and recurring
sounds over tens of minutes.

\section*{Authors}
\addcontentsline{toc}{section}{Authors}

\begingroup
\raggedright
\textbf{Core contributors}\par\nobreak
Xin~Shu,
Jianwei~Yu,
Xingchen~Song,
Qixi~Zheng,
Haina~Zhu,
Yuhang~Dai,
Chaohong~Tan,
Yanni~Chen,
Yunjie~Ji,
Jingbei~Li,
Zengxi~Li,
Yexin~Lu,
Yiping~Peng,
Xiaoyu~Tian,
Tianzi~Wang,
Yuxin~Ye,
Jixing~Yu,
Sitong~Zhao,
Ruichen~Zheng,
Junyu~Dai,
Weiqin~Li,
Cheng~Wen,
Menglin~Wu,
Bajian~Xiang,
Han~Zhao,
Zhifu~Gao,
Zhendong~Peng,
Peiyao~Wang,
Yuzhong~Wu,
Daren~Chen,
Zheng~Li,
Gang~Qiao,
Biao~Tian,
Xuechun~Wang,
Bin~Yu,
Lei~Zhang,
Guangdong~Zhou,
Yuan~Zhou,
Shaodan~Wang,
Guoguo~Chen,
Xiangang~Li
\par
\smallskip

\textbf{Contributors}\par\nobreak
Luoyi~Sun,
Chengxi~Deng,
Xiaoyue~Duan,
Xinyue~Fan,
Yihan~Feng,
Yufei~Shi,
Haoxu~Wang,
Yiran~Wang,
Huaicheng~Zhang,
Ruonan~Zhang,
Tianyu~Zhao,
Yunjia~Li,
Jiajun~He,
Kaiyang~Qu,
Xie~Chen,
Lei~Xie
\par
\endgroup

\clearpage
\bibliographystyle{plain}
\bibliography{reference,src/experiments/references,src/related_work/references}

\clearpage
\appendix
\section{Supplementary evaluation protocol}
\label{sec:scoring}

\paragraph{Meeting Speaker Diarization.}
All systems receive the same 202 AISHELL-4 and 152 AMI excerpts. DER uses a
0.25-second boundary collar. For cpWER we score normalized Chinese characters
on AISHELL-4 and English words on AMI. The scorer excludes abnormal outputs,
including repetitive transcripts and predictions with more than twice the
reference speaker count. Each system's scores use the excerpts that pass
these filters.

\paragraph{Sound Event Grounding.}
We score all 400 positive queries over 387 recordings. A text judge sees
only the query and caption event descriptions and accepts synonyms and
translations. We compute temporal IoU between the union of matched caption
intervals and the union of reference intervals. An empty match, an invalid
caption or a missing judgment scores zero. All queries remain in the mean.

\paragraph{Speech and Speaker Attribute Identification.}
Language, Chinese dialect, gender and age group contribute equally to the
score despite different subset sizes (88, 128, 50 and 20 recordings,
respectively). Accuracy uses parseable outputs for each subset. For gender
and age, a missing or tied vote across speaker fields counts as an error.

\paragraph{Sound Effects and Music Understanding.}
Each reference event receives the highest semantic grade among caption
segments that overlap it in time, or zero for an empty match. Grades of
0, 1, 3 and 5 indicate an unrelated, weakly related, similar or specifically
matching sound, respectively. The benchmark score is 20 times the mean of the
music, other-sound and scene grades. The scene grade combines the description
with format, topic and style labels.

\paragraph{General Audio Understanding.}
The transcription score weights Chinese character error rate and English
word error rate equally. For local effects, a full or related semantic match
earns credit. Precision is computed over predicted effects and recall over
reference effects. For background questions, the scorer gives partial credit
for incomplete answers and a negative score for an explicit contradiction.

\paragraph{Paired comparisons.}
In paired meeting comparisons, an excerpt must pass the diarization filters
for both models. We compute
overlap recall and precision from pooled durations without a boundary collar.
For the reported 95\% intervals, we resample source meetings for meeting
metrics, clips for Sound Effects and Music Understanding, and recordings for SpotSound-Bench. Each bootstrap draw
keeps both systems' outputs and all evaluation items from each sampled
meeting, clip or recording together.

\clearpage
\section{GRPO reward components}
\label{app:reward}

\begin{table}[!htbp]
\centering
\small
\caption{Checks used to score a completed training caption. Validity is checked for every response. Content checks apply where the
recording has the corresponding supervision.}
\label{tab:active-rewards}
\begin{tabular}{@{}p{.30\linewidth}p{.66\linewidth}@{}}
\toprule
Component & Quantity assessed \\
\midrule
Response validity & Required fields, valid times and a complete sequence of turns. \\
Diarization & Missed, spurious and misattributed speaker time over the recording (DER). \\
Attributed transcription & Word errors under the best speaker assignment with time-constrained word alignment (tcpWER). \\
Overlapping speech & Recall and precision of the intervals when two or more speakers are active. \\
Speaker attributes & Gender and age for aligned speakers. \\
Speaking attributes & Mode, rate and volume for the relevant speaker and interval. \\
Nonverbal vocalizations & Recall and precision of vocal events matched by category and interval. \\
Language and dialect & Dominant language for a recording or agreement on language and dialect over labeled intervals. \\
Lyric omission & Fraction of annotated sung or rapped passages with insufficient time coverage or lyric-token recall. \\
Unmatched sound effects & Fraction of reference effects with no supported, time-intersecting match. \\
Sound-effect recall & Semantic and temporal coverage of reference effects, including missed duration. \\
Sound-effect precision & Contradictions and excess duration in supported comparisons. \\
Unmatched background & Fraction of reference background events left without a match. \\
Background description & Semantic and temporal coverage, contradictions and sustained omissions, including background music. \\
\bottomrule
\end{tabular}
\end{table}

\end{document}